\documentclass[%
reprint,
amsmath,amssymb,
aps,
prb,
floatfix,
]{revtex4-2}
\usepackage{color}
\usepackage{graphicx}
\usepackage{dcolumn}
\usepackage{bm}
\usepackage{amsmath}
\usepackage[hidelinks]{hyperref}

\begin{document}
	\raggedbottom
	
	\preprint{APS/123-QED}
	
	\title{Normal incidence Helical blockade and helicity-selective Andreev reflection in Kramers-Weyl semimetal--superconductor junctions}
	
	\author{Yan Qiu}
	\affiliation{School of Physics and Optoelectronic Engineering, Guangdong University of Technology, Guangzhou 510006, China}
			\affiliation{Guangdong Provincial Key Laboratory of Sensing Physics and System Integration Applications, Guangdong University of Technology, Guangzhou, 510006, China}
	\author{Yingyi Huang}
	\email[Contact author:]{yyhuang@gdut.edu.cn}
	\affiliation{School of Physics and Optoelectronic Engineering, Guangdong University of Technology, Guangzhou 510006, China}	
		\affiliation{Guangdong Provincial Key Laboratory of Sensing Physics and System Integration Applications, Guangdong University of Technology, Guangzhou, 510006, China}	
	\author{Jiebin Peng}
	\affiliation{School of Physics and Optoelectronic Engineering, Guangdong University of Technology, Guangzhou 510006, China}
		\affiliation{Guangdong Provincial Key Laboratory of Sensing Physics and System Integration Applications, Guangdong University of Technology, Guangzhou, 510006, China}	
	\author{Li Luo}
	\affiliation{School of Physics and Optoelectronic Engineering, Guangdong University of Technology, Guangzhou 510006, China}
		\affiliation{Guangdong Provincial Key Laboratory of Sensing Physics and System Integration Applications, Guangdong University of Technology, Guangzhou, 510006, China}	
	\author{Pan Li}
	\affiliation{School of Physics and Optoelectronic Engineering, Guangdong University of Technology, Guangzhou 510006, China}
		\affiliation{Guangdong Provincial Key Laboratory of Sensing Physics and System Integration Applications, Guangdong University of Technology, Guangzhou, 510006, China}	
	\author{Xin Zhang}
	\affiliation{School of Physics and Optoelectronic Engineering, Guangdong University of Technology, Guangzhou 510006, China}
		\affiliation{Guangdong Provincial Key Laboratory of Sensing Physics and System Integration Applications, Guangdong University of Technology, Guangzhou, 510006, China}	
	\date{\today}
	
	\begin{abstract}
		Andreev reflection in magnetic Weyl semimetals can be suppressed by an internode chirality blockade, where pairing connects distinct nodes and each Fermi pocket carries a single spin helicity tied to its node chirality. Here we disentangle helicity from chirality in a Kramers--Weyl semimetal--superconductor junction, where time-reversal symmetry pins the nodes to high-symmetry momenta and band curvature allows two concentric Fermi surfaces of opposite helicity to coexist around a single node, giving rise to an intranode \emph{normal-incidence helical blockade}. At normal incidence, spin conservation along the transport axis enforces strict helicity selection rules: when the excitation energy lies below the node doping level, interbranch Andreev reflection and intrabranch normal reflection are completely forbidden; when the excitation energy exceeds the doping level within the superconducting gap, retro- and specular Andreev reflections in the curved lower branch are deterministically separated by the incident helicity. Combined with oblique-incidence phase-space constraints and interface resonances, these selection rules drive the normalized subgap conductance from approximately $2$ at high doping to a suppressed plateau at low doping. Our findings identify quasiparticle helicity as a key microscopic degree of
		freedom governing Andreev reflection in Kramers--Weyl semimetals and point toward
		gate- and bias-tunable superconducting transport.
		
	\end{abstract}
	
	
	\maketitle
	
	
	\section{Introduction}
	\label{sec:introduction}
	Andreev reflection (AR) at a normal-metal--superconductor (NS) junction
	converts an incident electron into a reflected hole and a transmitted
	Cooper pair, providing a direct window into the interplay between
	superconductivity and electronic band topology~\cite{Beenakker1992,Zheng2021,Aggarwal2017,Kastalsky1991,Saxena2023,Setiawan2017,Liu2018GoosHanchen,DeJong1995,Yokoyama2006}. A striking
	example is the chirality blockade of Andreev reflection in
	inversion-symmetric magnetic Weyl semimetals (WSMs)~\cite{Bovenzi2017}:
	inversion maps each Weyl node onto a partner of opposite chirality, and for a chemical potential close to the nodes each node contributes a single Fermi pocket, whose spin helicity is tied to the chirality of that node, so that for subgap energies spin and orbital selection rules forbid intraorbital spin-singlet Andreev reflection between them when the magnetization lies in the plane of the interface. The chirality blockade can be lifted by interorbital
	pairing~\cite{Dutta2020}, by a spin-active or inversion-breaking
	interface~\cite{Bovenzi2017}, or by Fermi-arc
	states~\cite{Bovenzi2017,Faraei2019}---by changing the pairing channel,
	the interface, or by adding surface quasiparticles that bypass the bulk
	selection rule. Its very existence relies on pairing between two
	distinct nodes, which raises the question of whether Andreev reflection
	can be blocked by a quantum number internal to a single node.
	
	Kramers--Weyl (KW) nodes pinned to time-reversal-invariant momenta (TRIMs) in chiral crystals~\cite{Chang2018,He2021,Lemut_2020,Lemut_2022,Lv2020,PhysRevB.102.235144,PhysRevMaterials.8.L091801,Krieger2024WeylLocking,Das2023,GosalbezMartinez2023} provide a natural platform to address this question. More broadly, these twofold-degenerate nodes have been proposed across diverse low-symmetry chiral materials such as $\beta\text{-Ag}_2\text{Se}$~\cite{PhysRevB.96.165148,Wan_2018}, $(\text{TaSe}_4)_2\text{I}$~\cite{Kim2025,Shi2021,Gooth2019}, and elemental Te~\cite{PhysRevLett.125.216402,PhysRevLett.114.206401,Tan2022Spin}. They serve as the fundamental building blocks of chiral topological semimetals, which generalize into higher-Chern-number multifold fermions when enriched by cubic and nonsymmorphic symmetries~\cite{Bradlyn2016,Tang2017,Rao2019,Sanchez2019,Schroter2019,Hasan2021,Ascencio2023}. KW fermions---previously shown to enable intrinsic topological
	superconductivity~\cite{huang2026}---combine two key normal-state
	features that fundamentally alter Andreev reflection at an NS
	interface. First, because a TRIM is invariant under momentum inversion up to a reciprocal-lattice vector, an incident electron and its Andreev-reflected hole belong to the same KW node, ruling out the internode chirality blockade from the outset. Second, whereas a purely linear Weyl cone separates the two spin-helicity branches into upper and lower cones so that only one helicity is present at the Fermi level, the realistic dispersion around a KW node includes a quadratic scalar term that bends one branch back in energy~\cite{huang2026}. Consequently, two concentric Fermi surfaces of opposite helicity naturally coexist around the same node. Here chirality and helicity play distinct roles: chirality is the topological charge of the node~\cite{9mw9-rj8m,Ascencio2023}, which reverses with the handedness of the crystal and dictates the radial ordering of the two Fermi sheets, whereas helicity is a quantum number of the low-energy quasiparticles given by the projection of spin onto the momentum relative to the node. The coexistence of both helicities at a single node thus raises the question of whether the incident helicity alone can select which hole state participates in Andreev reflection.

\begin{figure}
	\centering
	\includegraphics[width=1\linewidth]{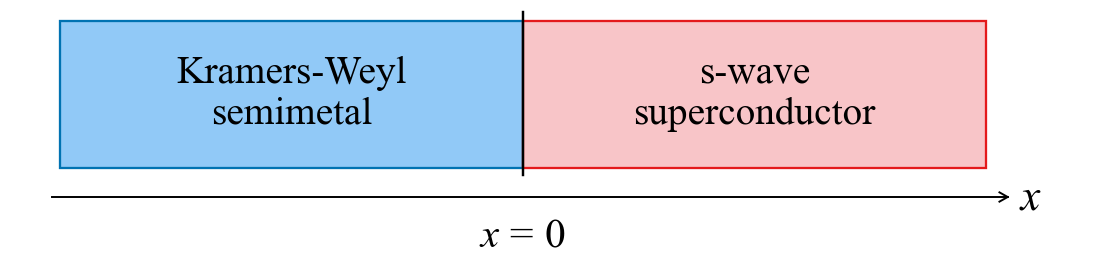}
	\caption{Geometry of the KW/$s$-wave NS junction. The black line at $x=0$ denotes the interface, modeled by a spin-independent potential barrier $V(x)=V_b\delta(x)$.}
	\label{fig:fig1}
\end{figure}

	In this paper, we show that Andreev reflection at a junction between a KW semimetal and a conventional $s$-wave superconductor (KW--SC) [Fig.~\ref{fig:fig1}] is fully helicity-selective at normal incidence. Conservation of the spin projection along the interface normal blocks all but one Andreev channel for each incident helicity. We call this selectivity the \emph{normal-incidence helical blockade}. Which channel survives depends on the energy $\mu_N-E$ of the missing electron relative to the KW node, where $\mu_N>0$ is the Fermi energy measured from the node and $E$ is the excitation energy measured from the Fermi level.
	At normal incidence and a fixed subgap excitation energy $0<E<\Delta$, we distinguish two regimes. In the high-chemical-potential regime ($\mu_N>E$), the two hole sheets belong to opposite helicity branches, and only intrabranch retroreflection is allowed. In the low-chemical-potential regime ($0<\mu_N<E$), the nonmonotonic lower band supports two concentric hole sheets as long as $\mu_N-E$ lies above the band minimum. The same selection rule then allows only specular Andreev reflection into the inner sheet for $\lambda_0=+$ and only retroreflection into the outer sheet for $\lambda_0=-$~\cite{Beenakker2006,PhysRevLett.108.077002,PhysRevB.96.155305,PhysRevB.108.024504,Cheng2020}.
	In both regimes, spin conservation forbids intrabranch normal reflection but permits interbranch normal reflection, so the Andreev reflection probability can be less than unity. At oblique incidence, finite transverse momentum shifts the thresholds for propagating hole modes, while transverse spin--orbit coupling relaxes the selection rule. For a transparent interface at high doping, nearly perfect intrabranch Andreev reflection persists over a broad angular range, nearly doubling the subgap conductance relative to its normal-state value. At low doping, stronger interbranch normal reflection, a narrower angular range for propagating holes, and an Andreev antiresonance at oblique incidence can bring the conductance close to its normal-state value.

The rest of this paper is organized as follows. Section~\ref{sec:model} introduces the KW-SC model. Section~\ref{sec:scattering} describes the scattering processes, the scattering states, and the transport coefficients. Section~\ref{sec:results} presents the results and the discussions, and Section~\ref{sec:conclusion} concludes the paper.

\section{\label{sec:model}Model Hamiltonian}

\subsection{\label{sec:kw_region}Kramers-Weyl Region}
The Kramers-Weyl semimetal in the region $x<0$ is described by the isotropic low-energy Hamiltonian~\cite{Chang2018,He2021} near a Weyl node of chirality $\chi = \pm 1$:
\begin{equation}
	H_0(\mathbf{k}) = t_l k^2 + \chi t_s \mathbf{k} \cdot \boldsymbol{\sigma} - \mu_N ,
\end{equation}
where $\mathbf{k}=(k_x,k_y,k_z)$ is the wave vector measured from the node with $k \equiv |\mathbf{k}|$, $t_l=\hbar^2/(2m)$ parameterizes the quadratic band curvature, $t_s$ is the spin-orbit coupling strength, $\mu_N$ is the chemical potential, and $\boldsymbol{\sigma}=(\sigma_x,\sigma_y,\sigma_z)$ denotes the vector of Pauli matrices.

Because $H_0(\mathbf{k})$ commutes with the helicity operator $\hat{h}_{\mathbf{k}} = \mathbf{k}\cdot\boldsymbol{\sigma}/k$, its eigenstates coincide with the normalized helicity eigenspinors
\begin{equation}
	u_\lambda(\mathbf{k}) = \frac{1}{N_\lambda(\mathbf{k})}\begin{pmatrix} k_z+\lambda k \\ k_x+ik_y \end{pmatrix},
\end{equation}
satisfying $\hat{h}_{\mathbf{k}}u_\lambda(\mathbf{k}) = \lambda u_\lambda(\mathbf{k})$ with helicity $\lambda = \pm 1$, and $N_\lambda(k)$ is the normalization factor. Without loss of generality, we henceforth focus on the $\chi = +1$ node (for $\chi = -1$, the helicity labels are simply inverted as $\lambda \to -\lambda$). The energy branch index $\eta \equiv \chi\lambda$ then coincides identically with the helicity $\lambda = \pm 1$, yielding the helicity-resolved dispersion
\begin{equation}
	E^e_\lambda(k) = t_l k^2 + \lambda\, t_s k - \mu_N.
\end{equation}

Unlike conventional inversion-symmetric magnetic WSMs---where linear Weyl cones ($t_l=0$) sit at $\pm\mathbf{K}_0$ with a single helicity per node and suffer from internode chirality blockade~\cite{Bovenzi2017,Saxena2023}---this TRIM-pinned KW cone preserves time-reversal symmetry and leverages the quadratic $t_l k^2$ term to host coexisting helicity-resolved Fermi branches ($\lambda = \pm 1$) within a single node.

At normal incidence ($k_y = k_z = 0$), the helicity operator reduces to $\hat{h}_{\mathbf{k}} = \mathrm{sgn}(k_x)\,\sigma_x$. Consequently, any state in the helical branch $\eta$ directly obeys
\begin{equation}
	\sigma_x u_\eta(k_x) = \eta\,\mathrm{sgn}(k_x) u_\eta(k_x),
\end{equation}
indicating that $u_\eta(k_x)$ collapses onto the $\sigma_x$ eigenstate $|u_{s_x}\rangle = \frac{1}{\sqrt{2}}(1, s_x)^T$ with spin polarization $s_x = \eta\,\mathrm{sgn}(k_x)$.

To describe the superconducting proximity effect, we introduce the electron-hole degree of freedom in the Nambu basis $\Psi_{\mathbf{k}} = (c_{\mathbf{k}\uparrow}, c_{\mathbf{k}\downarrow}, c_{-\mathbf{k}\downarrow}^\dagger, -c_{-\mathbf{k}\uparrow}^\dagger)^T$. Under the time-reversal transformation $\mathcal{T} = i\sigma_y \mathcal{K}$ (with $\mathcal{K}$ denoting complex conjugation), both momentum and spin are simultaneously flipped ($\mathbf{k}\to -\mathbf{k}$ and $\boldsymbol{\sigma}\to -\boldsymbol{\sigma}$), leaving the helicity operator $\hat{h}_{\mathbf{k}} = \mathbf{k}\cdot\boldsymbol{\sigma}/k$ strictly invariant. Consequently, the hole Hamiltonian takes the form $H_h(\mathbf{k}) = -\mathcal{T} H_0(-\mathbf{k}) \mathcal{T}^{-1} = -H_0(\mathbf{k})$, and the Bogoliubov--de Gennes (BdG) equation in the normal region ($x<0$) decouples as
\begin{equation}
	\begin{pmatrix} 
		H_0(\mathbf{k}) & 0 \\ 
		0 & -H_0(\mathbf{k})
	\end{pmatrix}
	\begin{pmatrix}
		\psi_{e\lambda}(\mathbf{k}) \\
		\psi_{h\lambda}(\mathbf{k})
	\end{pmatrix}
	= E
	\begin{pmatrix}
		\psi_{e\lambda}(\mathbf{k}) \\
		\psi_{h\lambda}(\mathbf{k})
	\end{pmatrix},
\end{equation}
where $E$ is the quasiparticle excitation energy measured relative to $\mu_N$, and both the electron and hole spinors share the exact same helicity eigenstate, $\psi_{e\lambda}(\mathbf{k}), \psi_{h\lambda}(\mathbf{k}) \propto u_\lambda(\mathbf{k})$. Solving the BdG equation yields the inverted hole excitation spectrum ($E^h_\lambda(k)= -E^e_\lambda(k)$):
\begin{equation}
	E^h_\lambda(k)  = \mu_N - t_l k^2 - \lambda\, t_s k.
\end{equation}

\subsection{\label{sec:sc_region}Superconducting Region}
The region $x>0$ is occupied by a conventional spin-singlet $s$-wave superconductor, described by the BdG Hamiltonian
\begin{equation}
	\mathcal{H}_S = \left( t_l \mathbf{k}^2 - \mu_S \right) \tau_z \sigma_0 + \Delta \tau_x \sigma_0.
\end{equation}

For an excitation energy $E$ and conserved transverse momentum $\mathbf{k}_\parallel$, the longitudinal wave vectors of the two Bogoliubov branches ($\zeta = \pm 1$) are given by
\begin{equation}
	q_{S\zeta} = \zeta\sqrt{\frac{\mu_S + i\zeta\gamma}{t_l} - k_\parallel^2},
	\label{eq:qS}
\end{equation}
where $\gamma = \sqrt{\Delta^2 - E^2} > 0$ for subgap excitations ($|E| < \Delta$), with the analytic continuation $\gamma = -i\operatorname{sgn}(E)\sqrt{E^2 - \Delta^2}$ above the gap ($|E| > \Delta$). Here the square-root branches are chosen such that $\operatorname{Im} q_{S\zeta} > 0$ for evanescent modes (ensuring exponential decay into $x > 0$) and positive longitudinal group velocity $v_{gx} > 0$ for propagating modes.

\section{\label{sec:scattering}Scattering Processes and Transport Coefficients}

\begin{figure*}[t]
	\centering
	\includegraphics[width=1\linewidth]{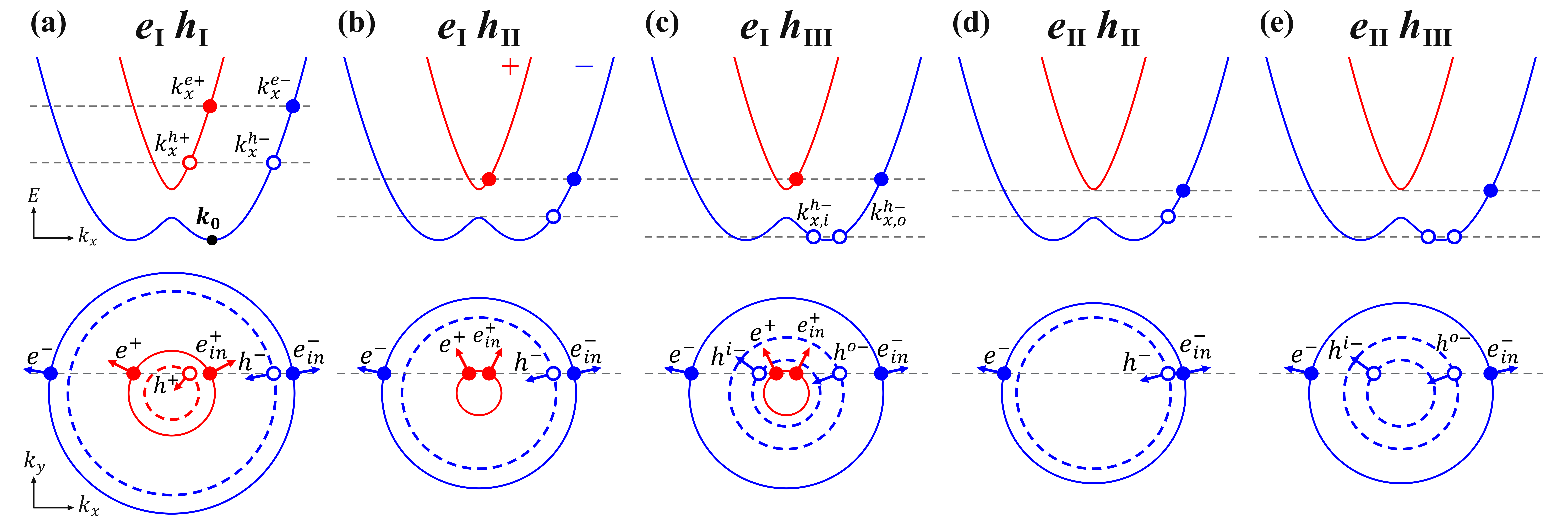}
	\caption{Schematics of the five physically accessible subgap scattering regimes: (a)~$e_{\mathrm{I}}h_{\mathrm{I}}$, (b)~$e_{\mathrm{I}}h_{\mathrm{II}}$, (c)~$e_{\mathrm{I}}h_{\mathrm{III}}$, (d)~$e_{\mathrm{II}}h_{\mathrm{II}}$, and (e)~$e_{\mathrm{II}}h_{\mathrm{III}}$. Top row: Normal-state band dispersions of the $\lambda = +1$ (red) and $\lambda = -1$ (blue) branches, where the upper and lower horizontal gray dashed lines mark the electron ($\varepsilon_e = \mu_N + E$) and hole ($\varepsilon_h = \mu_N - E$) excitation energies, with filled and open circles indicating the corresponding intersections in $k_x > 0$. Bottom row: Combined electron (solid circles) and hole (dashed circles) isoenergetic contours in the $k_x$--$k_y$ plane at $k_z = 0$, intersected by the conserved transverse-momentum line $k_y = k_\parallel$ (horizontal gray dashed line). Along $k_y = k_\parallel$, blue filled circles denote the incident electrons ($e_{\mathrm{in}}^\pm$), whereas red filled and open circles denote the normally reflected electrons ($e^\pm$) and Andreev-reflected holes ($h^+$, $h^{o-}$, and $h^{i-}$), respectively, with arrows indicating their semiclassical group-velocity directions. In panels~(c) and~(e), entering the Mexican-hat pocket (regime~$h_{\mathrm{III}}$) splits the $\lambda = -1$ hole contour into outer ($h^{o-}$) and inner ($h^{i-}$) sheets, driving retro- and specular Andreev reflections, respectively.}
	\label{fig:fig2}
\end{figure*}

\subsection{Kinematics and scattering channels}
\label{sec:finite_q_selection}
Owing to the spin--orbit splitting, both energy branches of the Kramers--Weyl semimetal can participate in the interfacial scattering process. For an electron excitation at energy $E$, solving the dispersion relation $t_l k^2 + \lambda t_s k - \mu_N = E$ yields up to three positive radial wave-vector roots: a single root from the monotonic upper branch ($\lambda = +1$) and up to two roots from the nonmonotonic lower branch ($\lambda = -1$), given explicitly by
\begin{subequations}
	\begin{align}
		k^{e+} &= \frac{-t_s + \sqrt{t_s^2 + 4t_l(\mu_N + E)}}{2t_l}, \\
		k^{eo- (ei-)} &= \frac{t_s \pm \sqrt{t_s^2 + 4t_l(\mu_N + E)}}{2t_l},
	\end{align}
\end{subequations}
where the superscripts ``$o$'' and ``$i$'' denote the outer ($k^{eo-} > k_0$) and inner ($k^{ei-} < k_0$) Fermi sheets of the $\lambda = -1$ branch around its radial minimum at $k_0 = t_s/(2t_l)$ with band bottom $-E_{min} = -t_s^2/(4t_l)$. $\mathbf{k}_\parallel$ across the $x=0$ interface, the corresponding longitudinal wave-vector magnitudes read $k_x^{e\alpha} = \sqrt{(k^{e\alpha})^2 - k_\parallel^2}$ ($\alpha \in \{+, o-, i-\}$ and $k_\parallel = |\mathbf{k}_\parallel|$).

Depending on the excitation energy $E$ and the transverse momentum magnitude $k_\parallel$, the available propagating channels divide into distinct kinematic regimes. For small transverse momenta ($k_\parallel < k_0$), three electron regimes ($e_{\mathrm{I}}$, $e_{\mathrm{II}}$, and $e_{\mathrm{III}}$) emerge as $\mu_N + E$ varies relative to the grazing thresholds \begin{equation}
	\mathcal{E}_\pm(k_\parallel) \equiv t_l k_\parallel^2 \pm t_s k_\parallel,
\end{equation}
which correspond to the energies of the $\lambda = \pm 1$ branches evaluated at $k = k_\parallel$: 
(i)~in regime~$e_{\mathrm{I}}$ [$\mu_N + E > \mathcal{E}_+(k_\parallel)$], two propagating modes ($k_x^{e+}$ and $k_x^{eo-}$) coexist; 
(ii)~in regime~$e_{\mathrm{II}}$ [$\mathcal{E}_-(k_\parallel) < \mu_N + E < \mathcal{E}_+(k_\parallel)$], the inner $\lambda = +1$ mode becomes evanescent, leaving only the single outer mode $k_x^{eo-}$ propagating; and 
(iii)~in regime~$e_{\mathrm{III}}$ [$-E_{min} < \mu_N + E < \mathcal{E}_-(k_\parallel)$], the $\lambda = +1$ branch is completely gapped out while both the outer and inner modes ($k_x^{eo-}$ and $k_x^{ei-}$) of the Mexican-hat pocket ($\lambda = -1$) become active. In regimes~$e_{\mathrm{I}}$ and $e_{\mathrm{II}}$, only the outer sheet of the $\lambda = -1$ branch survives, and we set $k^{e-} \equiv k^{eo-}$. For zero transverse momentum ($k_\parallel = 0$), the two thresholds merge at $\mathcal{E}_\pm(0) = 0$ and regime~$e_{\mathrm{II}}$ vanishes.

By particle--hole symmetry, the reflected hole modes follow directly via the substitution $E \to -E$. The radial wave vectors for the $\lambda = +1$ hole branch ($k^{h+}$) and the outer/inner sheets of the $\lambda = -1$ hole branch ($k^{ho-}$ and $k^{hi-}$) are given by
\begin{subequations}
	\begin{align}
		k^{h+} &= \frac{-t_s + \sqrt{t_s^2 + 4t_l(\mu_N - E)}}{2t_l}, \\
		k^{ho- (hi-)} &= \frac{t_s \pm \sqrt{t_s^2 + 4t_l(\mu_N - E)}}{2t_l},
	\end{align}
\end{subequations}
with longitudinal components $k_x^{h\alpha} = \sqrt{(k^{h\alpha})^2 - k_\parallel^2}$ ($\alpha \in \{+, o-, i-\}$). Their propagating conditions mirror those of the electrons under $\mu_N + E \to \mu_N - E$, defining the analogous hole kinematic regimes~$h_{\mathrm{I}}$, $h_{\mathrm{II}}$, and $h_{\mathrm{III}}$. Specifically, in regime~$h_{\mathrm{III}}$, both the outer ($o$-) and inner ($i$-) hole sheets of the $\lambda = -1$ branch are present [see Fig.~\ref{fig:fig2}(c)]; in all other regimes, only the outer sheet exists and we identify $k^{h-} \equiv k^{ho-}$ [see Fig.~\ref{fig:fig2}(b)]. Since an actual Andreev scattering process simultaneously involves incident/reflected electrons and reflected holes at fixed $(\mu_N, E, k_\parallel)$, the interfacial transport is governed by the composite scattering regimes $e_{\ell}h_{\ell'}$ ($\ell,\ell'\in\{\mathrm{I},\mathrm{II},\mathrm{III}\}$).

Because an incident electron at excitation energy $E > 0$ and its Andreev-reflected hole probe the normal-state dispersion at $\varepsilon_e = \mu_N + E$ and $\varepsilon_h = \mu_N - E$, respectively, the condition $\varepsilon_e > \varepsilon_h$ strictly excludes three of the nine formal combinations ($e_{\mathrm{II}}h_{\mathrm{I}}$, $e_{\mathrm{III}}h_{\mathrm{I}}$, and $e_{\mathrm{III}}h_{\mathrm{II}}$). Furthermore, for $\mu_N \ge 0$, the electron energy $\varepsilon_e > 0$ always lies above the Mexican-hat pocket (excluding $e_{\mathrm{III}}h_{\mathrm{III}}$), leaving precisely five physically accessible subgap scattering regimes: $e_{\mathrm{I}}h_{\mathrm{I}}$, $e_{\mathrm{I}}h_{\mathrm{II}}$, $e_{\mathrm{I}}h_{\mathrm{III}}$, $e_{\mathrm{II}}h_{\mathrm{II}}$, and $e_{\mathrm{II}}h_{\mathrm{III}}$ [for normal incidence, the transition from $e_{\mathrm{I}}h_{\mathrm{I}}$ to $e_{\mathrm{I}}h_{\mathrm{III}}$ across $E = \mu_N$ is illustrated in Fig.~\ref{fig:fig2}(a)].

\begin{figure}
	\centering
	\includegraphics[width=1\linewidth]{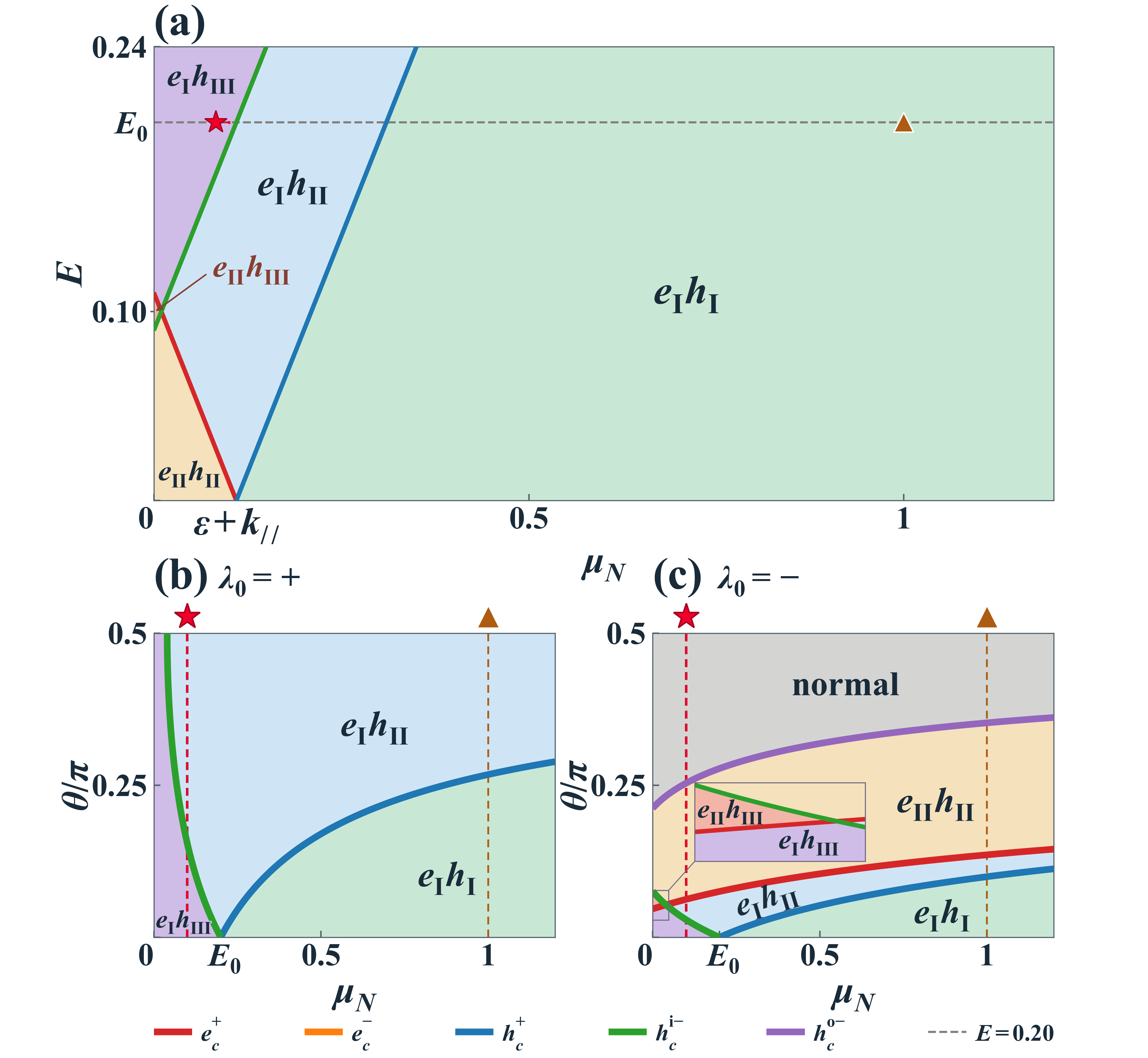}
	\caption{Phase diagrams of subgap scattering channels.
			(a)~Phase diagram in the $\mu_N-E$ plane at fixed transverse momentum $k_\parallel = 0.1$, where the horizontal gray dash-dotted line marks the fixed bias $E_0 = 0.20$.
			(b),~(c)~Angle-resolved phase diagrams in the \textcolor{blue}{$\mu_N-\theta$} plane at fixed energy $E=E_0 = 0.20$ for incident electron helicity $\lambda_0 = +$ and $\lambda_0 = -$, respectively.
			Thick colored curves indicate the propagation thresholds of the respective channels.
			Vertical dotted lines and symbols (star and triangle) mark the representative parameter cuts analyzed in Sec.~IV.
			Other parameters: $\Delta = 0.24$, $\mu_S = 2.0$, $t_l=1$, $t_s=1$}
		\label{fig:fig3}
\end{figure}

Finally, pairing the electron ($e_{\mathrm{I}}, e_{\mathrm{II}}$) and hole ($h_{\mathrm{I}}, h_{\mathrm{II}}, h_{\mathrm{III}}$) kinematic conditions yields the global subgap scattering phase diagrams shown in Fig.~\ref{fig:fig3}. Figure~\ref{fig:fig3}(a) maps these composite regimes in the $(\mu_N, E)$ plane at a representative transverse momentum $k_\parallel = 0.1$, with grazing thresholds $\mathcal{E}_+(k_\parallel)$ and $\mathcal{E}_-(k_\parallel)$. The red solid line [$\mu_N + E = \mathcal{E}_+(k_\parallel)$] and blue solid line [$\mu_N - E = \mathcal{E}_+(k_\parallel)$], intersecting at $(\mu_N, E) = (\mathcal{E}_+(k_\parallel), 0)$, mark the boundaries where the $e^+$ and $h^+$ channels become evanescent, thereby partitioning the plane into the $e_{\mathrm{I}}h_{\mathrm{I}}$ (green), $e_{\mathrm{I}}h_{\mathrm{II}}$ (blue), and $e_{\mathrm{II}}h_{\mathrm{II}}$ (yellow) phases. In the upper-left region [$\mu_N - E < \mathcal{E}_-(k_\parallel)$], crossing the blue dotted threshold [$\mu_N - E = \mathcal{E}_-(k_\parallel)$] drives the reflected holes into the Mexican-hat pocket (regime~$h_{\mathrm{III}}$), giving rise to the $e_{\mathrm{I}}h_{\mathrm{III}}$ (purple) and $e_{\mathrm{II}}h_{\mathrm{III}}$ (orange) phases that host split retro- ($h^{o-}$) and specular ($h^{i-}$) double Andreev reflections. The star and triangle on the vertical dotted line mark the representative parameters analyzed in Sec.~IV.

To directly connect the $\mu_N-E$ phase diagram with angle-resolved
transport, Figs.~\ref{fig:fig3}(b) and \ref{fig:fig3}(c) display the
scattering phase diagrams in the $\mu_N-\theta$ plane at a fixed
bias $E_0 = 0.20$ [upper horizontal dash-dotted line in
Fig.~\ref{fig:fig3}(a)] for $\lambda_0 = +$ and $\lambda_0 = -$
electron injections, respectively. At normal incidence,
$k_\parallel = 0$ ($\theta = 0^\circ$), where
$\mathcal{E}_+(0) = \mathcal{E}_-(0) = 0$, the
$h_{\mathrm{I}}/h_{\mathrm{II}}$ and
$h_{\mathrm{II}}/h_{\mathrm{III}}$ boundaries meet at $\mu_N = E_0$.
For injection from channel $\lambda_0$, the conserved transverse
wave vector is
$k_\parallel = k^{\lambda_0}\sin\theta$,
where $k^{\lambda_0}$ is the magnitude of the incident
electron wave vector and $\theta$ is measured from the interface
normal. At fixed $\mu_N$ and $E_0$, increasing $\theta$ increases
$k_\parallel$, mapping the energy thresholds
$\mu_N \pm E_0 = \mathcal{E}_\pm(k_\parallel)$ in
Fig.~\ref{fig:fig3}(a) onto the upward-bending critical-angle
trajectories in the $\mu_N-\theta$ plane. These trajectories are
determined by
\begin{equation}
	\theta_c^{\lambda_0,\alpha}(\mu_N)
	= \arcsin[k^\alpha(\mu_N,E_0)/k^{\lambda_0}(\mu_N,E_)],
\end{equation}
where $k^\alpha(\mu_N,E_0)$ is the wave-vector magnitude of the
corresponding outgoing branch $\alpha$. When
$0 \leq k^\alpha/k^{\lambda_0} \leq 1$, this condition marks the
vanishing of its normal wave-vector component, beyond the critical
angle, that branch becomes evanescent.
For $\lambda_0 = +$ injection [Fig.~\ref{fig:fig3}(b)], a single
V-shaped critical-angle boundary separates the low-angle
$e_{\mathrm{I}}h_{\mathrm{I}}$ regime [bounded by
$\mu_N - E_0 = \mathcal{E}_+(k_\parallel)$ for $\mu_N > E_0$,
blue curve] and $e_{\mathrm{I}}h_{\mathrm{III}}$ regime [bounded by
$\mu_N - E_0 = \mathcal{E}_-(k_\parallel)$ for $\mu_N < E_0$,
green curve] from the high-angle $e_{\mathrm{I}}h_{\mathrm{II}}$
regime. In contrast, for $\lambda_0 = -$ injection
[Fig.~\ref{fig:fig3}(c)], the larger incident wave-vector magnitude,
$k^{eo-} > k^{e+}$, allows $k_\parallel$ to reach successive
thresholds as $\theta$ increases: (i) closing $h^+$
[$\mu_N - E_0 = \mathcal{E}_+(k_\parallel)$, blue] or $h^{i-}$
[$\mu_N - E_0 = \mathcal{E}_-(k_\parallel)$, green],
(ii) closing $e^+$
[$\mu_N + E_0 = \mathcal{E}_+(k_\parallel)$, red], and finally 
(iii) closing the outer hole branch $h^{o-}$ (purple), above which
all hole modes become evanescent and total normal reflection sets
in (top gray region). The vertical dotted lines in
Figs.~\ref{fig:fig3}(b) and \ref{fig:fig3}(c) mark the representative
doping cuts analyzed in Sec.~IV.

\subsection{Scattering states and reflection probabilities}
To illustrate the scattering formalism, we consider an incident electron-like quasiparticle injected from the Kramers--Weyl semimetal ($x < 0$) in the $\lambda_0$ branch with excitation energy $E$, longitudinal wave vector $k_x^{e\lambda_0}$. Factoring out the common plane-wave factor $e^{i\mathbf{k}_\parallel \cdot \mathbf{r}_\parallel}$, the scattering wave function reads

\begin{equation}\label{eq:psiN}
	\begin{aligned}
		\Psi_N(x<0) &= e^{i k_x^{e\lambda_0} x}
		\begin{pmatrix} u_{\lambda_0}(\mathbf{k}^{e\lambda_0}) \\ 0 \end{pmatrix} \\[2pt]
		&\quad + \sum_{\alpha} r_n^{\lambda_0,\alpha} e^{-i k_x^{e\alpha} x}
		\begin{pmatrix} u_{\lambda_\alpha}(\tilde{\mathbf{k}}^{e\alpha}) \\ 0 \end{pmatrix} \\[2pt]
		&\quad + \sum_{\alpha} r_a^{\lambda_0,\alpha} e^{i \rho_\alpha k_x^{h\alpha} x}
		\begin{pmatrix} 0 \\ u_{\lambda_\alpha}(\mathbf{k}_r^{h\alpha}) \end{pmatrix},
	\end{aligned}
\end{equation}
where $\tilde{\mathbf{k}}^{e\alpha} = (-k_x^{e\alpha}, \mathbf{k}_\parallel)$, and $\rho_\alpha = \pm 1$ is determined by the requirement of an outgoing group velocity ($v_x < 0$) into the $x < 0$ region, with $\mathbf{k}_r^{h\alpha}$ being the associated reflected hole wave vector. The channel index $\alpha$ runs over $\{+, -\}$ in regime $e_{\mathrm{I}}/h_{\mathrm{I}}$, $\{-\}$ in regime $e_{\mathrm{II}}/h_{\mathrm{II}}$, and $\{o-, i-\}$ in regime $e_{\mathrm{III}}/h_{\mathrm{III}}$, with helicities $\lambda_+ = +$ and $\lambda_- = \lambda_{o-} = \lambda_{i-} = -$.
For the reflected holes, $\rho_+ = \rho_{o-} = +1$ and $\rho_{i-} = -1$, with
$\mathbf{k}_r^{h\alpha} = (s_\alpha k_x^{h\alpha}, \mathbf{k}_\parallel)$
(i.e., $\mathbf{k}^{h+}$, $\mathbf{k}^{ho-}$, and $\tilde{\mathbf{k}}^{hi-}$),
reflecting the fact that the outer and inner hole states of the $\lambda = -1$ branch reside on opposite sides of the $k_x = 0$ plane while both carry left-moving probability flux ($v_x^h < 0$).
$u_\pm(\mathbf{k})$ are the helicity eigenspinors defined in Sec.~II. Here, $r_n^{\lambda_0, \alpha}$ and $r_{a}^{\lambda_0, \alpha}$ represent the normal and Andreev reflection amplitudes. Any coefficient vanishes identically when the corresponding channel becomes evanescent or kinematically unavailable. 

In the $s$-wave superconducting lead ($x > 0$), the transmitted Bogoliubov quasiparticle wave function is given by
\begin{equation}\label{eq:psiS}
	\Psi_S(x>0)
	=
	\sum_{\zeta=\pm1} e^{i q_{S\zeta}x}
	\bigl(
	t_{\zeta,1}\mathcal{V}_{\zeta,1}
	+t_{\zeta,2}\mathcal{V}_{\zeta,2}
	\bigr),
\end{equation}
where
$\mathcal{V}_{\zeta,1}
=(E+i\zeta\gamma,\,0,\,\Delta,\,0)^{\mathrm T}$
and
$\mathcal{V}_{\zeta,2}
=(0,\,E+i\zeta\gamma,\,0,\,\Delta)^{\mathrm T}$
are the superconducting Nambu spinors.
Here, $q_{S\zeta}$ and $\gamma$ are defined in
Sec.~\ref{sec:sc_region}, and $t_{\zeta,1}$ and
$t_{\zeta,2}$ are the transmission amplitudes
in the two spin channels.

To describe interface scattering, we allow for a scalar barrier
$V_b\delta(x)\tau_z$ at the abrupt SOC step $x=0$, where the
longitudinal SOC term is Hermitized as
$\frac{1}{2}\{b(x),-i\partial_x\}\sigma_x\tau_z$ with
$b(x)=t_s\Theta(-x)$. Integrating the BdG equation across
the interface gives the matching conditions~\cite{FisherLee1981}
\begin{equation}
	\begin{aligned}
		\Psi_N(0^-) = \Psi_S(0^+) &\equiv \Psi(0), \\
		t_l\bigl[\partial_x\Psi_S(0^+)-\partial_x\Psi_N(0^-)\bigr]
		&= \left(V_b+\frac{i t_s}{2}\sigma_x\right)\Psi(0),
	\end{aligned}
	\label{eq:boundary_conditions}
\end{equation}
where the spin-dependent term follows from the SOC step rather
than an added barrier. For $V_b=0$ the derivative remains
discontinuous due to the SOC step alone. We also characterize the
barrier strength by 
$Z = \frac{V_b}{t_s}$.\par

The normal-reflection and Andreev-reflection probabilities for an incident electron
with helicity $\lambda_0$ are
\begin{equation}
	\begin{aligned}
		R_n^{\alpha}
		&=
		\operatorname{Re}\!\left[
		\frac{k_x^{e\alpha}}{k_x^{e\lambda_0}}
		\right]
		\frac{k^{e\lambda_0}}{k^{e\alpha}}
		\left|r_{n}^{\lambda_0,\alpha}\right|^2,
		\\
		R_a^{\alpha}
		&=
		\mathcal{A}(E)\operatorname{Re}\!\left[
		\frac{k_x^{h\alpha}}{k_x^{e\lambda_0}}
		\right]
		\frac{k^{e\lambda_0}}{k^{h\alpha}}
		\left|r_{a}^{\lambda_0,\alpha}\right|^2,\\
		\mathcal{A}(E)
		&=
		\frac{\sqrt{t_s^2+4t_l(\mu_N-E)}}{\sqrt{t_s^2+4t_l(\mu_N+E)}}.
	\end{aligned}
	\label{eq:andreev-reflection}
\end{equation}

For subgap energies $0\le E<\Delta$, no propagating quasiparticle modes exist in the superconductor. Conservation of probability current therefore requires, for each open incident channel,$\sum_{\alpha} R_n^{\alpha} + \sum_{\alpha} R_a^{\alpha} = 1,
	\label{eq:current-conservation}$
\par
For \(E>\Delta\), propagating quasiparticle modes become available in the superconductor, and conservation of probability current requires the total reflection and transmission probabilities to sum to unity for each open incident channel.
\begin{figure}
	\centering
	\includegraphics[width=1\linewidth]{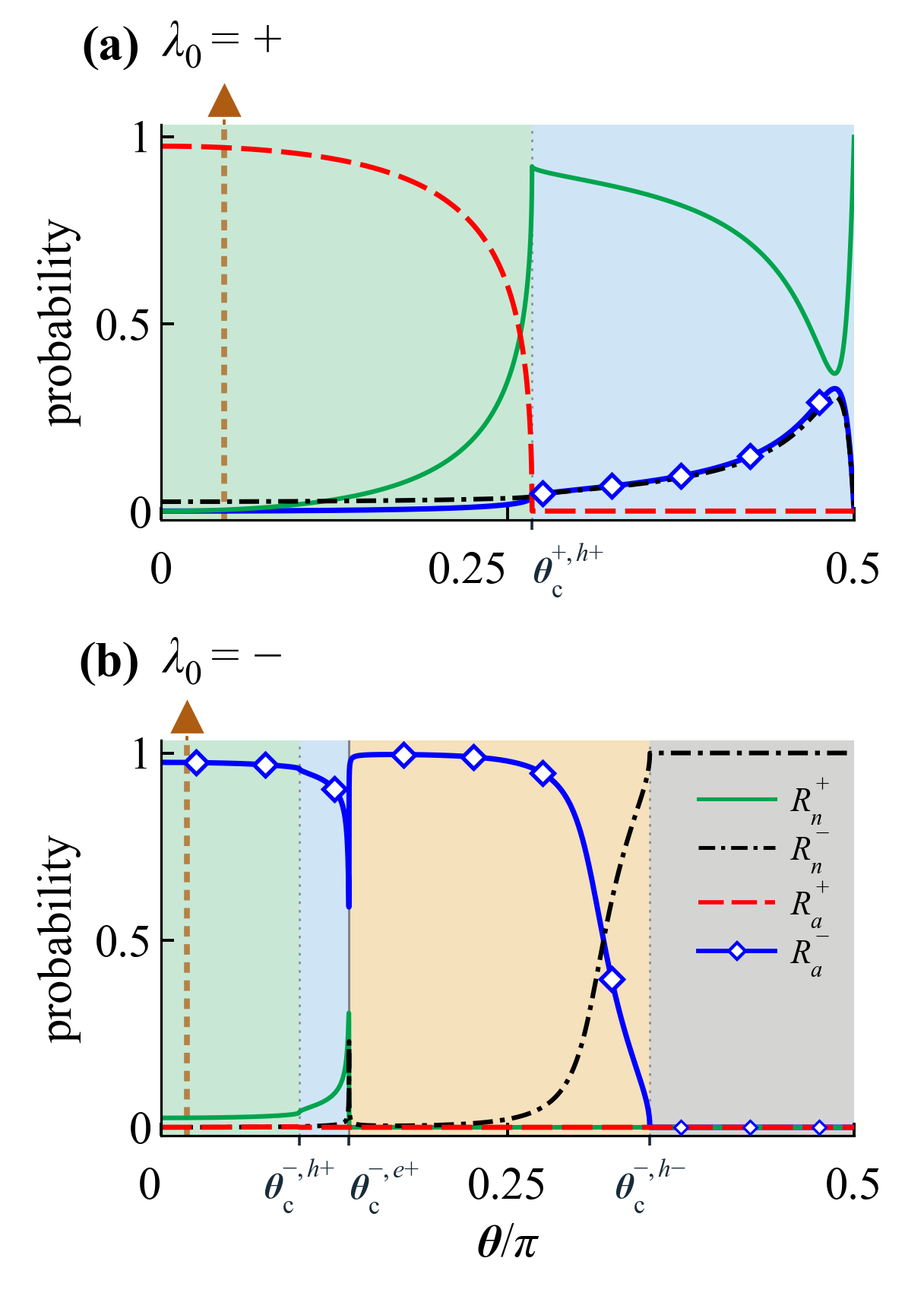}
\caption{
		Channel-resolved reflection probabilities as functions of the
		normalized incidence angle $\theta/\pi$ for electrons incident from
		(a)~the $\lambda_0=+$ and (b)~the $\lambda_0=-$ helicity branches
		at $E=0.20$ and $\mu_N=1.0$.
		In each panel, the triangle and vertical dashed line indicate
		the incidence angle for $k_\parallel=0.10$, corresponding to
		the triangle in Fig.~\ref{fig:fig3}(a).The symbol $\theta_c^{\lambda_0,\alpha}$ denotes the critical
		angle for closure of channel $\alpha$ for incident helicity
		$\lambda_0$.
}
	\label{fig:fig4}
\end{figure}

\section{Results and Discussion}\label{sec:results}
\subsection{High-chemical-potential regime:
	Helicity-selective Andreev reflection and its angular evolution}

Guided by the phase diagram in Fig.~\ref{fig:fig3}(a),
we select a representative parameter point at $E=0.20$
and $\mu_N=1.0$, for which both hole branches are
kinematically accessible at normal incidence.
Figures~\ref{fig:fig4}(a) and \ref{fig:fig4}(b) show the
angle-resolved reflection probabilities for electrons injected
from the $\lambda_0=+$ and $\lambda_0=-$ helicity branches,
respectively. We focus on how helicity selection at normal
incidence shapes the reflection spectra as the incidence angle
increases.

At normal incidence ($\theta=0$), intrabranch
normal reflection and interbranch Andreev reflection are both
forbidden, although the corresponding outgoing channels are
propagating. Their suppression therefore originates from a
spin-helicity selection rule rather than a kinematic channel
closure.
Specifically, when $\mathbf{k}_\parallel=0$, the momentum is
purely longitudinal along the interface normal, so the
helicity operator reduces to $\hat{h}=\mathrm{sgn}(k_x)\sigma_x$
and both the BdG Hamiltonian and the interface matching
conditions preserve the eigensectors of $\sigma_x$.
In the helicity basis, a right-moving incident electron
($k_x>0$) in branch $\lambda_0$ ($\mu_N>E$) collapses onto the
$\sigma_x$ eigenstate $|u_{\lambda_0}\rangle$ with spin
eigenvalue $s_x=\lambda_0$. Note that here we have assume $\chi=+1$. For the opposite node $\chi=-1$, all $s_x$ labels reverse, leaving the selection rules unchanged.
Because normal reflection reverses the longitudinal momentum
($k_x<0$), a reflected electron in branch $\lambda$ acquires
the opposite helicity projection and occupies the spin state
$|u_{-\lambda}\rangle$ with $s_x=-\lambda$. By contrast,
within the time-reversed hole basis adopted here, a reflected
hole $h^\lambda$ shares the identical spinor
$|u_\lambda\rangle$ ($s_x=\lambda$) as the incident
electron of the same branch.
In Nambu$\otimes$spin space, normal reflection is governed by
the particle-conserving diagonal scattering block
($\propto\tau_z\otimes\sigma_0$), whereas Andreev reflection is
driven by the particle--hole converting off-diagonal $s$-wave
pairing block ($\propto\tau_x\otimes\sigma_0$).
Despite acting on different Nambu sectors, both processes act
as the identity $\sigma_0$ in spin space and therefore cannot
couple orthogonal helicity-spin sectors, as dictated by the
vanishing matrix element
$\langle u_{-\lambda_0}|\sigma_0|u_{\lambda_0}\rangle=0$.
Consequently, the intrabranch reflected electron
($|u_{-\lambda_0}\rangle$) and the interbranch reflected
hole ($|u_{-\lambda_0}\rangle$) both lie in the spin sector
orthogonal to that of the incident electron
($|u_{\lambda_0}\rangle$), yielding

	\begin{equation}
	r_n^{\lambda_0,\lambda_0}
	(\mathbf{k}_\parallel=0)=0,
	\qquad
	r_a^{\lambda_0,-\lambda_0}
	(\mathbf{k}_\parallel=0)=0.
\end{equation}
Consequently, the only spin-allowed reflection processes at
normal incidence in this regime are interbranch normal
reflection and intrabranch Andreev reflection.
These selection rules determine which amplitudes must vanish,
but do not fix the relative weights of the allowed channels.
In particular, the absence of intrabranch normal reflection
does not imply vanishing total normal reflection, since the
interbranch normal-reflection channel remains open.
The nearly unit intrabranch Andreev-reflection probability
found for the present parameters therefore reflects the
quantitative wave-function matching at the interface, rather
than a requirement imposed by the spin-helicity selection rule
alone.
Upon varying $\mu_N$, the reflection probabilities may change,
and the selection rule must be applied to the outgoing modes
available in the resulting regime; the underlying conservation
of the $\sigma_x$ eigensectors remains unchanged.

For $\lambda_0=+$ injection [Fig.~\ref{fig:fig4}(a)],
the normal-incidence Andreev response is carried exclusively
by the $h^+$ channel. At finite incidence angles, the transverse
spin--orbit term $t_s k_y\sigma_y$ mixes the
$\sigma_x$ sectors and allows interbranch reflection.
As $\theta$ increases, the intrabranch Andreev probability
$R_a^+$ decreases, while $R_n^+$ rises and develops a cusp
at the $h^+$ cutoff,
$\theta_c^{+,h+}\approx0.26$.
Beyond this threshold, the intrabranch hole mode is evanescent,
but Andreev reflection survives through the $h^-$ channel:
$R_a^-$, which vanishes exactly at normal incidence,
becomes appreciable at oblique incidence and reaches
approximately $0.33$ at larger angles.
The spectrum thus illustrates the lifting of the
normal-incidence helicity restriction, followed by a
redistribution of Andreev reflection into the remaining
propagating hole branch.

For $\lambda_0=-$ injection [Fig.~\ref{fig:fig4}(b)],
the intrabranch $h^-$ channel selected at normal incidence
continues to dominate over a broad angular window.
In particular, $R_a^-\approx1$ for
$0\leq\theta\lesssim\pi/3$, even as the system crosses
several kinematic regimes identified in the phase diagram.
The interbranch channels acquire only small reflection
weights, apart from a narrow cusp near the $e^+$ cutoff,
so their successive closures do not substantially alter
the dominant Andreev response.
This persistence contrasts with the stronger redistribution
of reflection weight in panel~(a), showing that the relaxation
of the normal-incidence selection rule need not produce
strong interbranch scattering.
As $\theta$ approaches the $h^-$ cutoff at
$\theta_{c}^{-,ho-}\approx0.35$, however,
$R_a^-$ falls to zero. Beyond this angle, no propagating
hole channel remains, and total intrabranch normal reflection
sets in, with $R_n^-=1$.

Together, the two panels distinguish the exact helicity
selection at normal incidence from its parameter-dependent
angular continuation: symmetry determines which Andreev
channel is forbidden at $\theta=0$, whereas interface matching
and kinematic channel availability determine the reflection
weights at finite angles.


\subsection{Low-chemical-potential regime:
	Helicity-selective double Andreev reflection and its angular evolution}

\begin{figure}
	\centering
	\includegraphics[width=1\linewidth]{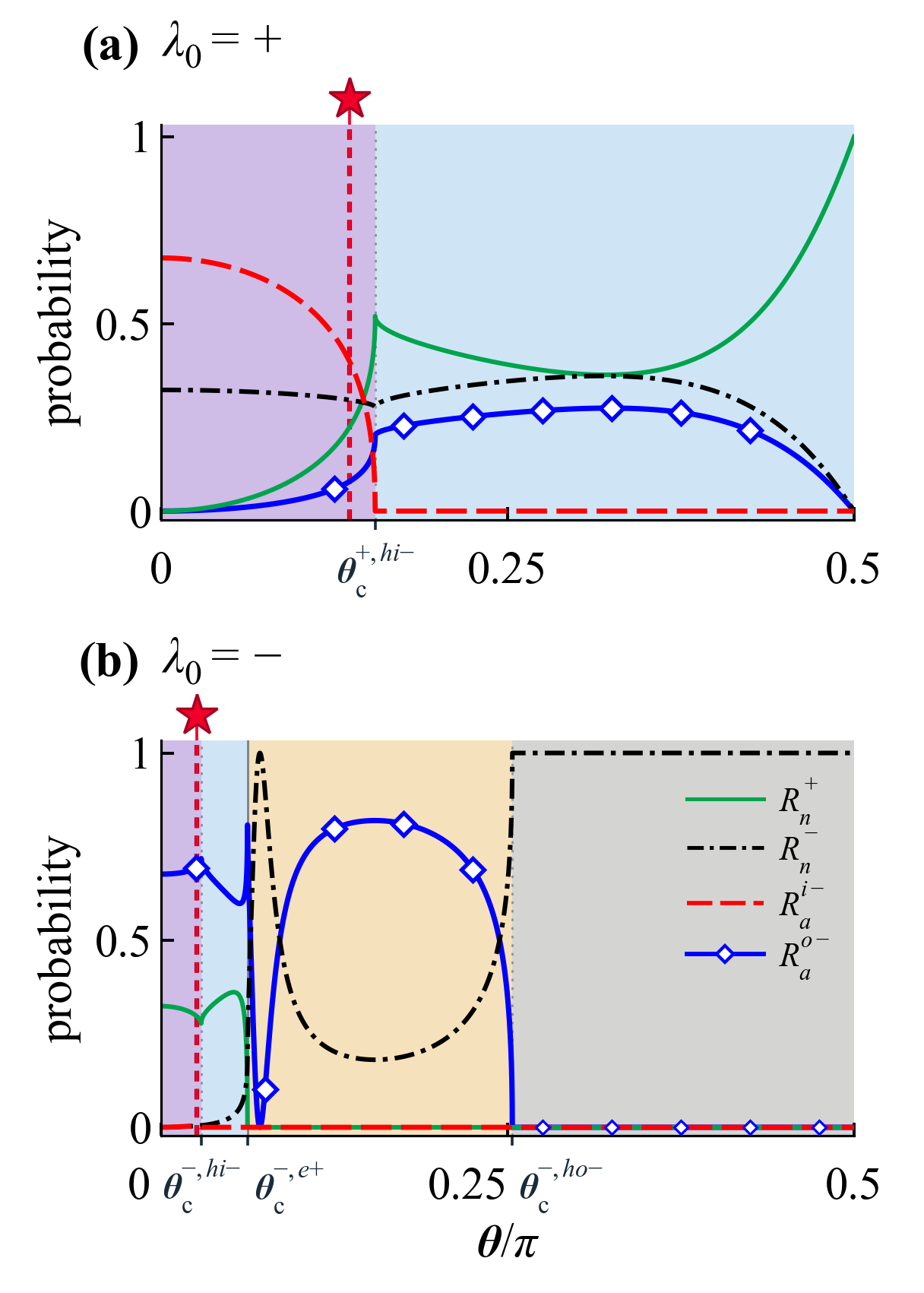}
\caption{
	Channel-resolved reflection probabilities as functions of the
	normalized incidence angle $\theta/\pi$ for electrons incident from
	(a)~the $\lambda_0=+$ and (b)~the $\lambda_0=-$ helicity branches
	at $E=0.20$ and $\mu_N=0.10$.
	At normal incidence, only the inner hole sheet ($h^{i-}$) contributes
	to Andreev reflection in (a), and only the outer hole sheet ($h^{o-}$)
	in (b). Both sheets belong to the negative-helicity branch.}
\label{fig:fig5}
\end{figure}

We next select $E=0.20$ and $\mu_N=0.10$, with
$\Delta=0.24$, $\mu_S=2.0$, and $k_z=0$.
At normal incidence, this parameter point lies in the
$e_{\mathrm{I}}h_{\mathrm{III}}$ regime, where the inner and
outer hole sheets of the lower-helicity branch are both
kinematically accessible.
We denote the corresponding reflected hole channels by
$h^{i-}$ and $h^{o-}$, respectively, with $h^{o-}$ explicitly
identifying the outer-sheet channel denoted by $h^-$ in the
preceding subsection.
Unlike the high-chemical-potential case, where the two hole
channels have opposite helicities, these two channels share
the same helicity but support specular and retro Andreev
reflection, respectively.
Figures~\ref{fig:fig5}(a) and \ref{fig:fig5}(b) show how this
two-sheet structure modifies the helicity-selective reflection
spectra for $\lambda_0=+$ and $\lambda_0=-$ injection.

At normal incidence ($\mathbf{k}_\parallel=0$), the same
$\sigma_x$ eigensector conservation as in the
high-chemical-potential regime constrains both normal and
Andreev reflection. Because the helicity operator reduces to
$\hat{h}=\mathrm{sgn}(k_x)\sigma_x$, a right-moving incident
electron ($k_x>0$) in branch $\lambda_0$ and a left-moving
reflected electron ($k_x<0$) in branch $\lambda_0$ collapse onto
the spin eigenstates $|u_{\lambda_0}\rangle$ ($s_x=\lambda_0$)
and $|u_{-\lambda_0}\rangle$ ($s_x=-\lambda_0$), respectively.
Since the diagonal normal-scattering block
($\propto\tau_z\otimes\sigma_0$) acts as the identity $\sigma_0$
in spin space, the vanishing overlap
$\langle u_{-\lambda_0}|\sigma_0|u_{\lambda_0}\rangle=0$
forbids intrabranch normal reflection while allowing interbranch
normal reflection. The hole-sector selection, however, changes
because the inner and outer reflected hole modes of the
lower-helicity branch ($\lambda_0=-$) have opposite signs of $k_x$:
$h^{i-}$ has $k_x<0$ and collapses onto $|u_+\rangle$
($s_x=+1$), whereas $h^{o-}$ has $k_x>0$ and collapses onto the
orthogonal spinor $|u_-\rangle$ ($s_x=-1$). Because the
off-diagonal singlet pairing block
($\propto\tau_x\otimes\sigma_0$) also preserves the $\sigma_x$
spinor via $\langle u_{-\lambda_0}|\sigma_0|u_{\lambda_0}\rangle=0$,
conversion into the orthogonal hole sheet vanishes, yielding
\begin{equation}
	\begin{aligned}
		r_n^{+,+}(\mathbf{k}_\parallel=0)&=r_a^{+，o-}(\mathbf{k}_\parallel=0)=0,\\
		r_n^{-,-}(\mathbf{k}_\parallel=0)&=r_a^{-，i-}(\mathbf{k}_\parallel=0)=0,
	\end{aligned}
\end{equation}

Consequently, $\lambda_0=+$ injection ($|u_+\rangle$) allows
only interbranch normal reflection into $e^-$ and specular
Andreev reflection into $h^{i-}$, whereas $\lambda_0=-$
injection ($|u_-\rangle$) selects interbranch normal
reflection into $e^+$ and retro Andreev reflection into
$h^{o-}$. For the present parameters, the selected Andreev and
interbranch normal-reflection channels carry probabilities of
approximately $0.68$ and $0.32$, respectively; unlike the nearly
perfect Andreev response at high chemical potential, this
substantial normal reflection stems from quantitative interface
wave-function matching rather than a relaxation of the
spin-helicity selection rule. The same conserved spinor
projection $|u_{\lambda_0}\rangle$ thus selects intrabranch
hole conversion at high chemical potential, but
helicity-selective inner-sheet specular ($h^{i-}$) or
outer-sheet retro ($h^{o-}$) conversion at low chemical
potential. Although both hole sheets are propagating in
$e_{\mathrm{I}}h_{\mathrm{III}}$, their mutual spin
orthogonality ($\langle u_-|u_+\rangle=0$) restricts each
incident helicity to a single reflected hole sheet at normal
incidence, whereas their simultaneous participation requires
oblique incidence ($\mathbf{k}_\parallel\neq 0$), where the
transverse spin--orbit coupling mixes the $|u_\pm\rangle$
sectors.

For $\lambda_0=+$ injection [Fig.~\ref{fig:fig5}(a)],
finite transverse momentum mixes the $\sigma_x$ sectors
and activates the outer-sheet retro-reflection channel,
so that specular and retro Andreev reflection can coexist
at oblique incidence.
The inner-sheet contribution $R_a^{i-}$ vanishes at
$\theta_c^{hi-}
	=\arcsin\!\left(\frac{k^{hi-}}{k^{e+}}\right)
	\approx0.154,$
where the inner hole mode becomes evanescent and $R_n^+$
develops a cusp.
This threshold corresponds to the
$e_{\mathrm{I}}h_{\mathrm{III}}
\rightarrow e_{\mathrm{I}}h_{\mathrm{II}}$ boundary along
the low-chemical-potential cut in Fig.~\ref{fig:fig3}(b).
Beyond it, Andreev reflection survives through $h^{o-}$,
with $R_a^{o-}$ reaching approximately $0.27$,
although normal reflection dominates at large angles.
This evolution parallels the transfer of Andreev weight
from $h^+$ to $h^-$ in the high-chemical-potential case.
Here, however, the disappearing channel is the inner
sheet of the lower-helicity branch, and its closure removes
the specular component of double Andreev reflection.

For $\lambda_0=-$ injection [Fig.~\ref{fig:fig5}(b)],
the outer-sheet retro-reflection channel selected at normal\textbf{}
incidence remains dominant at small angles, while the
inner-sheet specular channel acquires only a small weight.
Along the corresponding cut in Fig.~\ref{fig:fig3}(c),
the inner hole, upper-helicity electron, and outer hole
channels close successively at
$
	\theta_c^{-,hi-}
	\approx0.029,
	\theta_c^{-,e+}
	\approx0.062,
	\theta_c^{-,ho-}
	\approx0.253.$
The first two thresholds separate
$e_{\mathrm{I}}h_{\mathrm{III}}$,
$e_{\mathrm{I}}h_{\mathrm{II}}$, and
$e_{\mathrm{II}}h_{\mathrm{II}}$, respectively.
At normal incidence, $R_a^{o-}\approx0.68$ and
	$R_n^+\approx0.32$. As the incidence angle increases,
	$R_a^{o-}$ exhibits a nonmonotonic variation before
	reaching approximately $0.81$ near $\theta_c^{-,e+}$,
	whereas $R_n^+$ vanishes at this threshold.
Unlike the nearly unit Andreev response at high chemical
potential, substantial normal reflection is therefore
already present at small incidence angles.
Just beyond the $e_{\mathrm{I}}h_{\mathrm{II}}$–$e_{\mathrm{II}}h_{\mathrm{II}}$ boundary($\theta_c^{-,e+}$), the Andreev reflection probability exhibits an isolated zero while the outer hole channel remains propagating, indicating an Andreev antiresonance rather than a kinematic channel cutoff.
At larger angles, $R_a^{o-}$ recovers to a broad maximum
of approximately $0.82$, before vanishing at
$\theta_c^{-,ho-}$.
Only beyond this final threshold does the absence of all
propagating hole modes enforce total intrabranch normal
reflection, with $R_n^-=1$.

Together, these spectra show that the same normal-incidence
spin conservation produces different helicity-resolved
Andreev pathways depending on the hole-sheet structure.
At low chemical potential, within the two-sheet hole regime
$0<E-\mu_N<t_s^2/(4t_l)$, a spin-conserving interface at
strictly normal incidence permits only the inner-sheet
specular-type Andreev channel for $\lambda_0=+$ injection
and only the outer-sheet retro-type channel for
$\lambda_0=-$ injection.
This perfect channel selectivity applies to the
Andreev-reflected component, rather than implying unit
electron-to-hole conversion probability, since interbranch
normal reflection remains symmetry allowed.
Away from normal incidence, transverse spin--orbit coupling
mixes the two spin sectors and permits simultaneous
double Andreev reflection into both hole sheets while both
channels remain propagating.
The resulting angular response differs markedly from the
broad near-unity Andreev plateau at high chemical potential:
normal reflection carries appreciable weight, the
$\lambda_0=-$ Andreev response is strongly nonmonotonic,
and the final hole-channel cutoff occurs at a smaller
incidence angle.

\subsection{Differential conductance}

\begin{figure}[t]
	\centering
	\includegraphics[width=1\linewidth]{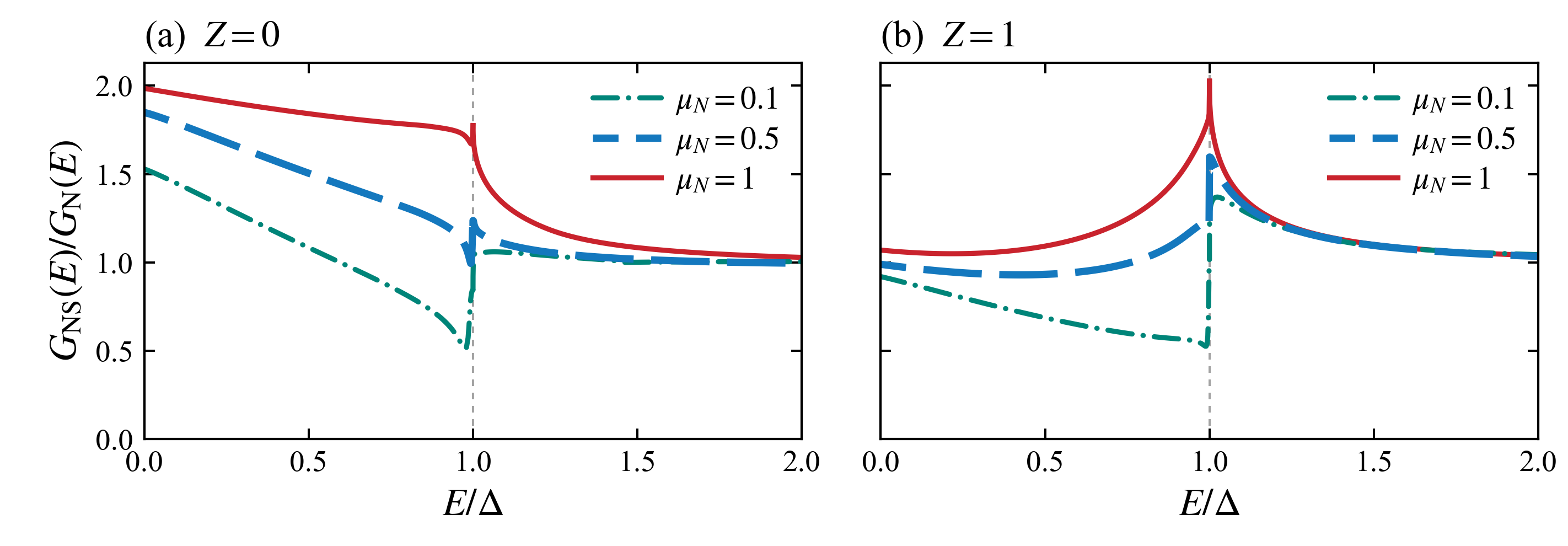}
	\caption{$G_{NS}/G_N$ versus $E/\Delta$ for (a) $Z=0$ and (b) $Z=1$ for $\mu_N=0.1,0.5$ and $1$.All contributions use the same total
		$G_N(E,\mu_N)$ obtained with $\Delta=0$ at otherwise identical parameters.}
	\label{fig:fig6}
\end{figure}

To connect the mode-resolved reflection probabilities to charge transport,
we evaluate the zero-temperature differential conductance per unit
interface area within the Blonder--Tinkham--Klapwijk (BTK) formalism~\cite{BTK1982}.
Setting $E = eV$ for positive bias, we obtain
\begin{equation}
	\begin{split}
		G_{\mathrm{NS}}(E) ={}& \frac{e^2}{h}\sum_{\lambda_0=\pm}
		\int_{\mathcal{D}_{\lambda_0}(E)}
		\frac{d^2k_{\parallel}}{(2\pi)^2}\\[-2pt]
		&\times\bigl[1 - \mathcal{R}_{n}^{\lambda_0}(\mathbf{k}_{\parallel},E)
		+ \mathcal{R}_{a}^{\lambda_0}(\mathbf{k}_{\parallel},E)\bigr],
	\end{split}
	\label{eq:conductance}
\end{equation}
where $\mathcal{R}_{n}^{\lambda_0} = \sum_{\alpha} R_{n}^{\alpha}$ and
$\mathcal{R}_{a}^{\lambda_0} = \sum_{\alpha} R_{a}^{\alpha}$ denote the total normal and
Andreev reflection probabilities for an incident electron in branch $\lambda_0$,
obtained by summing the flux-normalized reflection probabilities
[Eq.~\eqref{eq:andreev-reflection}] over all propagating reflected modes $\alpha$
(both intrabranch and interbranch).
The integration domain $\mathcal{D}_{\lambda_0}(E)$ spans the transverse
momenta $\mathbf{k}_{\parallel}$ for which the incoming electron branch $\lambda_0$
propagates. For the parameter regime considered here, the two spin-split
incident branches are uniquely labeled by $\lambda_0=\pm$, so the summation
in Eq.~\eqref{eq:conductance} accounts for all incoming channels.

In the subgap regime ($0 \le E < \Delta$), quasiparticle transmission into the
superconductor vanishes, and probability-current conservation enforces
branch-resolved unitarity,
$\mathcal{R}_{n}^{\lambda_0}(\mathbf{k}_{\parallel},E) + \mathcal{R}_{a}^{\lambda_0}(\mathbf{k}_{\parallel},E) = 1$,
for each propagating incident state. Consequently, every transverse mode in
$\mathcal{D}_{\lambda_0}(E)$ contributes an integrand kernel
$1 - \mathcal{R}_{n}^{\lambda_0} + \mathcal{R}_{a}^{\lambda_0} = 2\mathcal{R}_{a}^{\lambda_0}$ to $G_{\mathrm{NS}}(E)$.
Expressed in terms of the incident polar angle $\theta$ on an isotropic Fermi
surface of radius $k^{e\lambda_0}(E)$, the transverse phase-space measure becomes
$d^2k_{\parallel} = [k^{e\lambda_0}(E)]^2 \sin\theta\cos\theta\, d\theta\, d\phi$
(equivalently, proportional to $d(\sin^2\theta)$), which naturally suppresses
grazing-incidence trajectories through the longitudinal projection factor $\cos\theta$.
When normalized by the normal-state conductance $G_{\mathrm{N}}(E)$---evaluated at
the same energy, chemical potentials, and barrier strength with $\Delta=0$---the
subgap conductance ratio takes the compact form
$G_{\mathrm{NS}}(E)/G_{\mathrm{N}}(E) = 2\langle \mathcal{R}_{a}\rangle / \langle T_{\mathrm{N}}\rangle$,
where the angle brackets denotes the phase-space sum over both $\lambda_0=\pm$
branches and $T_{\mathrm{N}}^{\lambda_0} = 1 - \mathcal{R}_{n}^{\lambda_0}|_{\Delta=0}$ is the
normal-state transmission probability.

Figure~\ref{fig:fig6} displays the normalized differential
conductance $G_{\mathrm{NS}}(E)/G_{\mathrm{N}}(E)$ for representative dopings
$\mu_N = 0.1, 0.5$, and $1.0$ in the barrier-free limit ($Z=0$) and in the
presence of a finite interfacial barrier ($Z=1.0$).

At $Z=0$ [Fig.~\ref{fig:fig6}(a)], high doping ($\mu_N = 1.0$)
yields nearly ideal normal-state transmission,
and the low-bias conductance approaches the Andreev-doubled plateau
$G_{\mathrm{NS}}/G_{\mathrm{N}} \approx 2$. This follows directly from the
angle-resolved scattering profile in Fig.~4(b) (at $E=0.2$): the dominant
$\lambda_0 = -$ branch sustains a near-unity intrabranch Andreev plateau
($R_{a}^{-} \approx 1$) up to $\theta_{c}^{-, ho-} \approx 0.35$
($\sin^2\theta_{c}^{-, ho-} \approx 80\%$ of the projected transverse phase space),
while grazing angles above $0.35\pi$ carry negligible $\sin\theta\cos\theta$
weight; meanwhile, intrabranch Andreev reflection in the $\lambda_0 = +$ branch
persists up to $\theta^{+,h+} \approx 0.26$ ($\sin^2\theta_c^{+} \approx 56\%$)
and is partially supplemented at larger angles by the obliquely activated
interbranch $h^{-}$ channel.

Lowering $\mu_N$ systematically suppresses the subgap conductance and induces a
downward tilt toward the gap edge, as bridged by the intermediate $\mu_N = 0.5$
curve and exemplified at $\mu_N = 0.10$ (where $G_{\mathrm{NS}}/G_{\mathrm{N}} \approx 1$
at $E = 0.20$). At this low chemical potential, the conductance reduction stems
directly from the modified angle-resolved reflection spectra in Fig.~\ref{fig:fig5}.
Already at normal incidence, sizable interbranch normal reflection
($\mathcal{R}_n^{-\lambda_0}(0) \approx 0.32$) lowers the forward conductance kernel
$2\mathcal{R}_a(0)$ from the ideal value of $2$ down to approximately $1.36$. Away from
normal incidence, the contracted hole Fermi surfaces restrict Andreev reflection
to much narrower angular windows, with the inner-sheet specular channel closing
at $\theta_c^{+,hi-} \approx 0.154$ for $\lambda_0 = +$ injection and all
propagating hole channels closing beyond $\theta_c^{-,ho-} \approx 0.253$ for
$\lambda_0 = -$ injection. Furthermore, the angle-averaged Andreev probability
$\langle R_a \rangle$ is substantially depleted by strong normal reflection at
large angles in the $\lambda_0 = +$ branch (where only a weak outer-sheet weight
$R_a^{o-} \lesssim 0.27$ survives above $\theta_c^{+,hi-}$) as well as the sharp
Andreev antiresonance just above $\theta_c^{-,e+} \approx 0.062$ in the
$\lambda_0 = -$ branch.

Introducing a finite barrier ($Z=1.0$) markedly suppresses the subgap ratio
$G_{\mathrm{NS}}/G_{\mathrm{N}}$ while generating sharp coherence peaks at
$E = \Delta$ [Fig.~\ref{fig:fig6}(b)]. Normalizing by
$G_{\mathrm{N}}(E)$ at the same $Z$ does not remove this barrier dependence,
because subgap Andreev reflection is a two-particle tunneling process scaling as
$\mathcal{R}_{a} \propto T_{\mathrm{N}}^2 \sim (1 + 2Z_{\mathrm{eff}}^2)^{-2}$, whereas
single-particle normal transmission scales linearly as
$T_{\mathrm{N}} \sim (1 + Z_{\mathrm{eff}}^2)^{-1}$. Furthermore, the effective
barrier $Z_{\mathrm{eff}}(\theta) \propto Z/\cos\theta$ grows at oblique
incidence, eroding the wide-angle Andreev plateaus from large angles inward and
redirecting flux into intrabranch and SOC-assisted interbranch normal
reflections. Conversely, near $E = \Delta$, BCS coherence sustains resonant
Andreev and quasiparticle tunneling against a barrier-suppressed denominator
$G_{\mathrm{N}}(E)$, converting the flat subgap plateau at $\mu_N = 1.0$ (and
$\mu_N = 0.5$) into a U-shaped profile with a prominent gap-edge peak, whereas
the $\mu_N = 0.1$ spectrum is comparatively less reshaped by $Z$ due to its
already large intrinsic Fermi-surface mismatch.

From a device perspective, these helicity-dependent selection rules
suggest opportunities for electrically tunable Andreev transport in
Kramers--Weyl semimetal--superconductor junctions. Varying the chemical
potential $\mu_N$ via electrostatic gating or doping tunes both the
accessible Andreev pathways and the subgap conductance response. At
normal incidence, the selection rules switch from intrabranch Andreev
reflection for $E<\mu_N$ to helicity-selected inner-sheet specular or
outer-sheet retro Andreev reflection in the two-sheet hole regime
[$0<E-\mu_N<t_s^2/(4t_l)$ with $E<\Delta$], although transverse
spin--orbit coupling at finite angles mixes the spin sectors and allows
both processes to contribute wherever the corresponding hole modes
propagate. Concurrently, the normalized subgap conductance exhibits a
pronounced chemical-potential dependence governed by normal-reflection
probabilities, hole-propagation windows, and the angular distribution of
Andreev reflection. While these features motivate gate-controlled
superconducting conductance modulation, establishing a
helicity-selective superconducting switch would require a quantitative
demonstration of gate control over the current carried by a selected
incident branch.

Experimentally, the predicted bias and chemical-potential evolution of
the normalized differential conductance $G_{\mathrm{NS}}(V)=dI/dV$ can
be probed using gate-tunable point-contact or planar-junction Andreev
spectroscopy. Because changes in interface transparency and
carrier-dependent Fermi-surface mismatch can also suppress subgap
conductance, isolating the intrinsic helicity-dependent response
requires independent interface characterization, while directly testing
the normal-incidence selection rules would benefit from angularly
selective injection and channel-resolving probes. Resolving these
features demands sufficiently low temperatures, weak spectral
broadening, and clean, approximately spin-inactive interfaces that
minimize disorder-induced interbranch or internode mixing as well as
spin-flip scattering, which otherwise modifies reflection amplitudes and
relaxes the selection rules. Extending this framework to anisotropic
band structures, triplet pairing, and spin-active interfaces would
further clarify how crystallographic orientation and pairing-spin
structure govern channel selection and its spectroscopic signatures.

\section{Conclusion}
\label{sec:conclusion}

In summary, we have studied quantum transport across a Kramers--Weyl semimetal/superconductor junction and uncovered an intranode helical blockade that replaces the internode chirality blockade of magnetic Weyl semimetals~\cite{Bovenzi2017}. Enforced by helicity conservation at normal incidence, this mechanism selectively closes reflection channels—forbidding interbranch Andreev and intrabranch normal reflection for $E<\mu_N$, and deterministically separating retro- and specular Andreev channels in the nonmonotonic lower branch for $\mu_N<E<\Delta$. Together with oblique-incidence phase-space constraints and interface resonances, these selection rules govern the evolution of the subgap differential conductance from $G_{\mathrm{NS}}/G_{\mathrm{N}}\approx 2$ in the high-doping regime to a suppressed plateau of $G_{\mathrm{NS}}/G_{\mathrm{N}}\approx 1$ in the low-doping regime.

\section*{Acknowledgements} \label{sec:acknowledgements}
This work was supported by the National Natural Science Foundation of China (Grants No. 12104099, No. 12274095, No. 12304057, No. 12604671), Guangzhou Basic and Applied Basic Research Project (Grant No. 2024A04J0272), Natural Science Foundation of Guangdong Province (Grant No. 2024A1515012802), Guangdong Basic and Applied Basic Research Foundation (Grant No. 2024A1515012802), Guangdong University of Technology SPOE Seed Foundation (Grant No. SF2024111501).

\bibliography{references}
\end{document}